\pdfoutput=1
\documentclass[letterpaper,twocolumn,10pt]{article}
\usepackage{usenix2019_v3}

\usepackage{graphicx}
\usepackage{amsmath}

\usepackage{booktabs}
\usepackage{multirow}
\usepackage{subcaption}
\usepackage{xspace}
\usepackage{scalerel}
\usepackage{tikz}
\definecolor{cf09021}{RGB}{240,144,33}
\definecolor{cefb61d}{RGB}{239,182,29}
\definecolor{ccccd2b}{RGB}{204,205,43}
\definecolor{c07a6aa}{RGB}{7,166,170}

\tikzset{
  kaustlogo/.pic={
  \path[fill=cf09021] (2.8502, 1.6591).. controls (2.9163, 1.7583) and (2.9494, 1.8812) .. (2.9447, 2.0041).. controls (2.9447, 2.0797) and (2.9353, 2.1554) .. (2.9116, 2.231).. controls (2.836, 2.1648) and (2.7935, 2.0703) .. (2.7935, 1.971).. controls (2.7982, 1.8623) and (2.8171, 1.7583) .. (2.8502, 1.6591);

  \path[fill=cf09021] (3.6632, 2.4673).. controls (3.6868, 2.3444) and (3.6962, 2.2215) .. (3.6962, 2.0986).. controls (3.6962, 1.6401) and (3.6064, 1.314) .. (3.4694, 1.0777).. controls (3.493, 1.073) and (3.5166, 1.073) .. (3.5403, 1.073).. controls (4.1831, 1.073) and (4.3202, 1.6685) .. (4.3202, 1.9285).. controls (4.3202, 2.3491) and (3.8948, 2.4579) .. (3.6632, 2.4673);

  \path[fill=cf09021] (3.0156, 1.9994).. controls (3.0203, 1.8481) and (2.9731, 1.7016) .. (2.8785, 1.5834).. controls (2.9022, 1.522) and (2.9353, 1.4653) .. (2.9683, 1.4085).. controls (3.096, 1.5551) and (3.1574, 1.763) .. (3.1574, 2.0325).. controls (3.1574, 2.1412) and (3.1385, 2.2499) .. (3.1054, 2.3491).. controls (3.0581, 2.3255) and (3.0156, 2.3019) .. (2.9731, 2.2688).. controls (3.0014, 2.1884) and (3.0156, 2.0939) .. (3.0156, 1.9994);

  \path[fill=cf09021] (3.2378, 2.0325).. controls (3.2378, 1.7016) and (3.148, 1.4842) .. (3.0156, 1.3424).. controls (3.0487, 1.2998) and (3.0912, 1.262) .. (3.1338, 1.2242).. controls (3.2756, 1.4038) and (3.3701, 1.6685) .. (3.3701, 2.0655).. controls (3.3701, 2.1884) and (3.3559, 2.3066) .. (3.3228, 2.4248).. controls (3.2756, 2.4106) and (3.2283, 2.3964) .. (3.1858, 2.3822).. controls (3.2189, 2.2735) and (3.2425, 2.1554) .. (3.2378, 2.0325);

  \path[fill=cf09021] (3.4694, 2.0655).. controls (3.4694, 1.6401) and (3.3654, 1.3566) .. (3.2141, 1.1628).. controls (3.2567, 1.1344) and (3.3039, 1.1155) .. (3.3512, 1.1013).. controls (3.4883, 1.3235) and (3.5781, 1.6449) .. (3.5781, 2.0986).. controls (3.5781, 2.2215) and (3.5639, 2.3444) .. (3.5403, 2.4673).. controls (3.5025, 2.4626) and (3.4599, 2.4579) .. (3.4126, 2.4484).. controls (3.4505, 2.3255) and (3.4694, 2.1979) .. (3.4694, 2.0655);

  \path[fill=cefb61d] (2.1837, 3.0298).. controls (2.5382, 3.0298) and (2.8313, 2.8927) .. (3.0203, 2.6706).. controls (3.0581, 2.7226) and (3.0912, 2.7793) .. (3.1196, 2.836).. controls (2.9494, 3.0487) and (2.6895, 3.1905) .. (2.335, 3.1905).. controls (2.0466, 3.181) and (1.763, 3.129) .. (1.4889, 3.0298).. controls (1.4936, 2.992) and (1.5078, 2.9542) .. (1.5267, 2.9211).. controls (1.7394, 2.992) and (1.9616, 3.0298) .. (2.1837, 3.0298);

  \path[fill=cefb61d] (3.2141, 3.3039).. controls (3.1905, 3.6253) and (3.0203, 4.1547) .. (2.4295, 4.1547).. controls (1.971, 4.1547) and (1.6969, 3.7246) .. (1.5692, 3.3937).. controls (1.867, 3.4883) and (2.1743, 3.5403) .. (2.4815, 3.545).. controls (2.7462, 3.5544) and (3.0062, 3.4694) .. (3.2141, 3.3039);

  \path[fill=cefb61d] (1.6732, 2.7367).. controls (1.7914, 2.7651) and (1.9143, 2.7745) .. (2.0372, 2.7745).. controls (2.2357, 2.7745) and (2.6186, 2.7367) .. (2.8407, 2.4957).. controls (2.888, 2.5288) and (2.9305, 2.5618) .. (2.9683, 2.6044).. controls (2.7982, 2.8171) and (2.5193, 2.9494) .. (2.1837, 2.9494).. controls (1.9757, 2.9494) and (1.7678, 2.9163) .. (1.5645, 2.8502).. controls (1.5976, 2.8076) and (1.6354, 2.7698) .. (1.6732, 2.7367);

  \path[fill=cefb61d] (2.7793, 2.4626).. controls (2.5713, 2.6753) and (2.2215, 2.7084) .. (2.0419, 2.7084).. controls (1.9427, 2.7084) and (1.8434, 2.6989) .. (1.7489, 2.6847).. controls (1.9757, 2.5193) and (2.3019, 2.4011) .. (2.5146, 2.4011).. controls (2.5997, 2.3964) and (2.6942, 2.4153) .. (2.7793, 2.4626);

  \path[fill=cefb61d] (2.335, 3.2898).. controls (2.7036, 3.2898) and (2.9778, 3.148) .. (3.1621, 2.9353).. controls (3.1858, 3.0062) and (3.2047, 3.0771) .. (3.2141, 3.1527).. controls (3.0534, 3.3181) and (2.8171, 3.4316) .. (2.4815, 3.4316).. controls (2.1554, 3.4221) and (1.8292, 3.3607) .. (1.522, 3.2567).. controls (1.5125, 3.2189) and (1.5031, 3.1763) .. (1.4936, 3.1385).. controls (1.763, 3.233) and (2.0466, 3.285) .. (2.335, 3.2898);

  \path[fill=ccccd2b] (0.7894, 2.3964).. controls (0.7894, 2.6658) and (0.9595, 2.8596) .. (1.1958, 3.0014).. controls (1.1628, 3.0251) and (1.1249, 3.044) .. (1.0871, 3.0534).. controls (0.865, 2.9116) and (0.7137, 2.7178) .. (0.7137, 2.472).. controls (0.7137, 2.2499) and (0.7941, 1.9663) .. (0.9406, 1.6921).. controls (0.9642, 1.6921) and (0.9879, 1.6969) .. (1.0115, 1.7063).. controls (0.8697, 1.9474) and (0.7894, 2.2026) .. (0.7894, 2.3964);

  \path[fill=ccccd2b] (0.9784, 2.3208).. controls (0.9784, 2.5524) and (1.1297, 2.7178) .. (1.3329, 2.8313).. controls (1.3187, 2.8644) and (1.2951, 2.8974) .. (1.2715, 2.9258).. controls (1.0493, 2.8029) and (0.8886, 2.6327) .. (0.8886, 2.3917).. controls (0.8886, 2.2073) and (0.9642, 1.971) .. (1.0966, 1.7394).. controls (1.1202, 1.7583) and (1.1391, 1.7725) .. (1.158, 1.7961).. controls (1.0446, 1.9852) and (0.9831, 2.1743) .. (0.9784, 2.3208);

  \path[fill=ccccd2b] (0.9312, 3.0865).. controls (0.9028, 3.0912) and (0.8744, 3.0912) .. (0.8461, 3.0912).. controls (0.5767, 3.0912) and (0.0, 2.8691) .. (0.0, 2.4579).. controls (0.0, 2.0183) and (0.4868, 1.7489) .. (0.8035, 1.6969).. controls (0.6665, 1.9757) and (0.5908, 2.2546) .. (0.5908, 2.472).. controls (0.5956, 2.7273) and (0.7279, 2.9305) .. (0.9312, 3.0865);

  \path[fill=ccccd2b] (1.1628, 2.2499).. controls (1.1628, 2.4011) and (1.2431, 2.5335) .. (1.3849, 2.6233).. controls (1.3849, 2.6706) and (1.3755, 2.7178) .. (1.3613, 2.7604).. controls (1.1817, 2.6611) and (1.0588, 2.5193) .. (1.0588, 2.3255).. controls (1.0682, 2.1648) and (1.1202, 2.0088) .. (1.2053, 1.867).. controls (1.2242, 1.8954) and (1.2384, 1.9285) .. (1.2526, 1.9568).. controls (1.2006, 2.0466) and (1.1675, 2.1459) .. (1.1628, 2.2499);

  \path[fill=ccccd2b] (1.2337, 2.2499).. controls (1.2384, 2.1743) and (1.2573, 2.1034) .. (1.2904, 2.0372).. controls (1.3471, 2.1979) and (1.3802, 2.3681) .. (1.3896, 2.5382).. controls (1.2904, 2.472) and (1.2337, 2.3633) .. (1.2337, 2.2499);

  \path[fill=c07a6aa] (2.2593, 1.366).. controls (1.9663, 1.3707) and (1.6874, 1.4842) .. (1.4794, 1.6827).. controls (1.4416, 1.6685) and (1.4085, 1.6543) .. (1.3755, 1.6354).. controls (1.5976, 1.3755) and (1.9237, 1.1628) .. (2.3161, 1.1628).. controls (2.4815, 1.158) and (2.6422, 1.1911) .. (2.7887, 1.262).. controls (2.7651, 1.3282) and (2.732, 1.3896) .. (2.6895, 1.4416).. controls (2.5477, 1.3896) and (2.4059, 1.3613) .. (2.2593, 1.366);

  \path[fill=c07a6aa] (1.0021, 1.3755).. controls (0.865, 1.2384) and (0.7799, 1.0871) .. (0.7799, 0.9312).. controls (0.7799, 0.3356) and (1.7063, 0.0) .. (2.0655, 0.0).. controls (2.4909, 0.0) and (2.6895, 0.2694) .. (2.7745, 0.553).. controls (2.6564, 0.5247) and (2.5335, 0.5105) .. (2.4106, 0.5105).. controls (1.815, 0.5152) and (1.3235, 0.9075) .. (1.0021, 1.3755);

  \path[fill=c07a6aa] (1.919, 1.7772).. controls (1.7914, 1.7772) and (1.6685, 1.7536) .. (1.5503, 1.711).. controls (1.7441, 1.5362) and (1.9994, 1.4369) .. (2.2593, 1.4369).. controls (2.387, 1.4322) and (2.5146, 1.4558) .. (2.6327, 1.4983).. controls (2.4059, 1.73) and (2.0514, 1.7772) .. (1.919, 1.7772);

  \path[fill=c07a6aa] (2.3113, 1.0824).. controls (1.8907, 1.0824) and (1.5362, 1.3187) .. (1.2998, 1.5976).. controls (1.2715, 1.5834) and (1.2478, 1.5692) .. (1.2195, 1.5503).. controls (1.4794, 1.1958) and (1.8812, 0.8981) .. (2.3586, 0.8981).. controls (2.5193, 0.8933) and (2.68, 0.9264) .. (2.8265, 0.9879).. controls (2.8265, 1.054) and (2.8171, 1.1202) .. (2.8029, 1.1817).. controls (2.6469, 1.1155) and (2.4815, 1.0777) .. (2.3113, 1.0824);

  \path[fill=c07a6aa] (2.3586, 0.7988).. controls (1.8481, 0.7988) and (1.418, 1.1202) .. (1.1391, 1.4983).. controls (1.1202, 1.4842) and (1.1013, 1.4653) .. (1.0824, 1.4511).. controls (1.3849, 1.0068) and (1.8481, 0.6334) .. (2.4106, 0.6334).. controls (2.5429, 0.6334) and (2.6753, 0.6523) .. (2.8029, 0.6901).. controls (2.8171, 0.7563) and (2.8218, 0.8224) .. (2.8265, 0.8886).. controls (2.68, 0.8272) and (2.5193, 0.7988) .. (2.3586, 0.7988);
}
}

\newcommand\kausticon{\mbox{\scalerel*{
\begin{tikzpicture}[yscale=1,transform shape]
\pic{kaustlogo};
\end{tikzpicture}
}{|}}}

\usepackage{enumitem}
\setlist{topsep=3pt plus 1pt, itemsep=1pt plus 1pt, parsep=0pt, partopsep=0pt}
\makeatletter
\def\section{\@startsection{section}{1}{\z@}{-2.2ex plus -.5ex minus -.2ex}{1.2ex plus .2ex}{\reset@font\large\bf}}
\def\subsection{\@startsection{subsection}{2}{\z@}{-1.8ex plus -.5ex minus -.2ex}{0.8ex plus .2ex}{\reset@font\normalsize\bf}}
\def\paragraph{\@startsection{paragraph}{4}{\z@}{1.2ex plus .4ex minus .2ex}{-1em}{\reset@font\normalsize\bf}}
\makeatother

\newcommand{\system}{\textsc{Sluice}\xspace}

\begin{document}

\title{\system: Scheduling Host Memory for KV-Cache Reloads on Multi-GPU Nodes}

\author{
{\rm Achref Rebai}\\
\kausticon\ KAUST
\and
{\rm Marco Canini}\\
\kausticon\ KAUST
}

\maketitle

\begin{abstract}
Long-context LLM serving keeps the key-value (KV) caches of inactive sessions
in host memory and reloads them into the GPU when a session returns. On
PCIe-attached GPU servers this reload now dominates the request. On an 8-GPU
Blackwell~B300 node it takes $64$--$95\%$ of time-to-first-token (TTFT),
because per-GPU compute has grown $18\times$ over four generations while the
host link has grown $4\times$. A reload uses only its own GPU's link, and the
links of the other GPUs are idle most of the time. Relaying a transfer through
those links is known, but existing multipath systems plateau at $245$\,GB/s
of the $442$\,GB/s available. We show that the limit is the host memory
system: with the pinned cache on one socket, that socket's DRAM, and not the
interconnect, sets the rate. Reads and writes share that memory,
so background offloads slow latency-critical reloads. We present \system,
which treats host memory as the resource to schedule. \system splits the
pinned KV pool across sockets, reads every part over links local to its
socket, and lets reloads go before offloads. It runs inside the KV management
layer, the only layer that both allocates the memory and knows which transfers
a user is waiting for. \system reaches $428$\,GB/s, $97\%$ of what eight links
can carry. With eight engines replaying multi-turn sessions at the arrival
times of a production trace, it lowers the median TTFT of reloading requests
by $4.3$--$4.4\times$ over direct transfers and by $1.48$--$1.86\times$ over a
relay that ignores placement. The same mechanisms lower the cold-start TTFT of
on-demand model loading by $6.2$--$6.7\times$.
\end{abstract}

\section{Introduction}
\label{sec:intro}
Long-context serving has made the KV cache the largest consumer of GPU
memory, and serving systems now spill it to host DRAM and read it back when a
later request shares a prefix~\cite{gao2024cachedattention,liu2024cachegen}.
That read sits on the critical path: until the cached prefix is resident, the
engine cannot begin prefill, so the reload directly affects
time-to-first-token (TTFT). Loading a model's weights on demand crosses the
same link in the same direction, and it dominates cold-start
latency~\cite{bai2020pipeswitch,fu2024serverlessllm}.

\begin{figure}[t]
  \centering
  \includegraphics[width=\columnwidth]{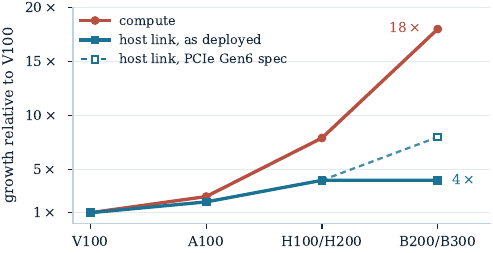}
  \caption{\textbf{Compute versus host bandwidth.} Per-GPU compute (dense half-precision
  throughput) and PCIe~$\times16$ bandwidth per direction, relative to V100:
  $18\times$ against $4\times$. The hollow square marks PCIe~Gen6, which deployed
  nodes do not reach. Compute figures for V100, A100 and H100 are from vendor
  datasheets~\cite{nvidiaV100,nvidiaA100,nvidiaH100}, and the Blackwell figure is from launch
  coverage~\cite{anandtech2024blackwell}. Link rates are the nominal
  rate of each PCIe generation.}
  \label{fig:compute-gap}
\end{figure}

Both transfers are slow for a structural reason. Each uses one
resource: the target GPU's own PCIe link, while the host node holds one such link per
GPU, and each socket's DRAM can feed about $255$\,GB/s, several links' worth. That imbalance is growing
(Figure~\ref{fig:compute-gap}): across four GPU generations, per-GPU compute grew $18\times$ while the
per-GPU host link grew $4\times$, and the link has
not improved at all since H100 (\S\ref{sec:background:node}).

Peer GPUs offer a way out. A GPU's host link may have spare bandwidth even
while the GPU is doing other work. NVLink between GPUs runs roughly $14\times$ wider than a host link, so a
slice can land in any GPU with a free link and reach the target from there at
little cost. Prior work relays host transfers this way.
DeepPlan~\cite{jeong2023deepplan} splits a model's load across GPUs and forwards
the parts over NVLink; MMA~\cite{tang2025mma} and
TurboBus~\cite{yang2026turbobus} generalize the relay to arbitrary host--GPU
traffic.
None of these systems evaluates prefix reuse with several engines sharing a
node. MMA measures reloads from a single engine, while DeepPlan and TurboBus
evaluate model loading and offloaded decoding.

Aggregation, however, buys much less than the link count suggests. On an 8-GPU
Blackwell~B300 node, a reload spread across four GPUs reaches $217.6$\,GB/s,
or $98\%$ of what four links can carry. Adding the other four links raises it to
$254.8$\,GB/s. Four PCIe links, each good for $55.3$\,GB/s on its own, together
contribute $37$\,GB/s.
Other relays hit the same wall. Tang et al.~\cite{tang2025mma} plateau near
$245$\,GB/s on a different platform. Yang et al.~\cite{yang2026turbobus} find
throughput peaking at four links and declining after, and attribute it to the
extra links crossing the inter-socket interconnect to reach pinned memory.

Indeed, the wall is the host memory system, and memory placement is crucial to
overcoming it. The KV cache is stored in a pool of pinned (page-locked) host
memory, whose placement determines which socket's DRAM serves reloads. With the
pool on one socket, that socket's DRAM caps the aggregate. With the pool split
but each part read from the other socket, the fabric between the sockets caps it
lower still. Splitting the pool across sockets and routing each slice through a
path local to its memory lets reloads use both sockets' DRAM without crossing
the fabric. This placement and routing brings aggregate throughput close to saturating all eight PCIe links.

MMA and TurboBus provide general-purpose transfer layers, but that abstraction
separates transfer decisions from the application context needed to make them.
Because neither layer owns the memory it reads, placement is left to the caller:
the transfer layer cannot decide where the bytes are placed. Nor can it infer urgency
from a generic copy's direction, so it schedules by size or arrival. Our insight
is that the KV management layer has both the control and the context the transfer
layer lacks:
it allocates the pinned pool before transfers and knows that a
reload blocks prefill while an offload can wait.

We present \system, which schedules host memory instead of the interconnect.
It keeps the peer relay of prior work and co-designs the KV management layer
with the transfer layer, so that the decisions the KV management layer makes
about placement and urgency reach the layer that moves the bytes.
\system{} splits the pinned KV pool across both sockets in proportion to the
PCIe paths each one drives, and routes every slice through a socket-local path.
Each socket's memory controllers serve reload slices routed through its local
PCIe paths, without crossing the fabric.
\system{} also classifies transfers by direction. Background offloads pause
for latency-critical reloads, up to a bounded budget. We implement both
mechanisms in LMCache~\cite{lmcache}, a mature KV management layer, at
layer-chunk granularity, and copy each chunk directly into paged GPU memory.
We evaluate it on a shared eight-GPU host, with one serving engine per GPU,
replaying production request arrivals and multi-turn sessions. Against both
unmodified vLLM and LMCache and a NUMA-oblivious multipath baseline, \system{}
reduces reload-request TTFT by coordinating the shared host resources these
systems leave unmanaged. The benefits of the relay and NUMA-split placement
extend beyond KV reloads to loading model weights from pinned host memory
(\S\ref{sec:eval:modelload}).

We make three contributions:

\begin{itemize}
  \item A characterization of KV-cache reloading across three serving regimes.
    Idle links offer opportunities for relay across all three regimes. In the
    high regime, where $82\%$ of requests reload from host memory, five of eight
    links are idle on average. As in prior studies~\cite{tang2025mma,yang2026turbobus},
    aggregation plateaus: on our B300 node, the eight-GPU aggregate of
    $254.8$\,GB/s leaves $42\%$ of the $442$\,GB/s eight-link ideal unused.
    We identify one socket's DRAM as the bottleneck: the aggregate is within
    $0.4\%$ of its $255.8$\,GB/s read bandwidth (\S\ref{sec:wall}).
  \item NUMA-aware placement and routing for KV reloads, with direction-aware
    arbitration of the shared memory budget. We split the pinned KV pool
    across sockets and route each portion through a GPU with a local PCIe
    path, using both sockets' memory bandwidth without crossing the
    inter-socket fabric. Aggregate throughput reaches $428.0$\,GB/s,
    $1.68\times$ the placement-blind aggregate and $97\%$ of the eight-link
    ideal. To prioritize reloads, we pause offloads while a reload is in
    flight, subject to a bounded pause budget so offloads cannot be delayed
    indefinitely (\S\ref{sec:design}).
  \item An implementation of \system{} and an evaluation on a state-of-the-art
    8-GPU Blackwell~B300 node. In serving experiments mimicking production arrivals and long-context multi-turn sessions, \system{} lowers the median TTFT of reloading requests by $4.3$--$4.4\times$
    over direct transfers and by $1.48$--$1.86\times$ over NUMA-oblivious
    multipath. The gain over multipath grows in the tail, to $1.58$--$1.99\times$
    at the p90.
    For on-demand model loading it lowers cold-start TTFT by
    $6.2$--$6.7\times$ (\S\ref{sec:impl}, \S\ref{sec:evaluation}).
\end{itemize}

\section{Background}
\label{sec:background}

\subsection{LLM Inference and the KV Cache}
\label{sec:background:inference}

Each transformer layer~\cite{vaswani2017attention} of an LLM keeps a key and a
value vector for every token it has processed, the KV cache, so that later
tokens need not recompute them. Serving a request runs a prefill pass over the
input, which builds the cache and produces the first token, and then decodes
the remaining tokens one at a time. The cache grows with the number of layers
and tokens, and at long contexts it competes with the weights for GPU
memory~\cite{kwon2023vllm}.

\paragraph{KV cache offloading.} To relieve that pressure, serving systems
migrate inactive cache entries to cheaper tiers such as host DRAM, NVMe, or
remote memory~\cite{sheng2023flexgen,rajbhandari2021zeroinfinity,gao2024cachedattention}.
That frees device memory for longer contexts and larger batches. The cost is one
more communication step whenever the data is needed again, so the benefit
depends on the bandwidth available to bring it back and on how well that
transfer overlaps computation~\cite{lee2024infinigen}. A parallel line of work
reduces the bytes instead of the time to move them, by evicting or quantizing
cache entries~\cite{zhang2023h2o,xiao2024streamingllm,liu2024kivi}. The two
approaches are complementary. A compressed cache still crosses the interconnect, and at long contexts
it is still gigabytes. Compression also trades model
quality for bytes, while the mechanisms in this paper are lossless. The
host-memory ceiling of \S\ref{sec:wall:anatomy} applies to whatever bytes
remain.

\paragraph{KV cache prefix reuse.} Offloading pays for itself because the same
prefix recurs. Multi-turn conversation, document question answering, and
retrieval-augmented generation~\cite{lewis2020rag} all resend a long, unchanged
context. Instead of re-running prefill over those tokens, the engine loads their
cached keys and values directly~\cite{zheng2024sglang,gim2024promptcache},
trading computation for a transfer~\cite{liu2024cachegen,yao2025cacheblend}.
Reuse turns the host tier into a cache instead of a spill area, and it puts that
reload on the TTFT critical path.

\paragraph{The KV management layer.} LMCache~\cite{lmcache} is a KV management
layer for vLLM that stores an engine's KV caches in host memory and moves them in
and out of GPU memory. It cuts a request's tokens into chunks of a fixed size, a
configuration parameter ($512$ tokens in our evaluation), and names each chunk
by a hash of every token up to its end, so a chunk is found only when the whole
prefix before it matches. After a request runs, the KV management layer stores each new chunk
in a pinned buffer in host memory, one tensor that holds all layers. When a
request arrives, the scheduler asks the KV management layer how many leading tokens it already
holds. Before the forward pass, the layer retrieves those chunks one after
another, copying each into the paged GPU blocks the engine assigned to it, and
prefill runs only on the tokens that remain. We build \system{} inside LMCache
and keep its chunking, naming and interface to the engine. What we change is how
a chunk's bytes move. LMCache copies each chunk over the target GPU's own PCIe
link. \system{} relays it through idle peer GPUs, splits the pinned pool across
sockets so that each slice is read from its own socket, and pauses offloads
while a reload is in flight (\S\ref{sec:design}).

\subsection{Node Organization}
\label{sec:background:node}

\begin{figure}
  \centering
  \includegraphics[width=\columnwidth]{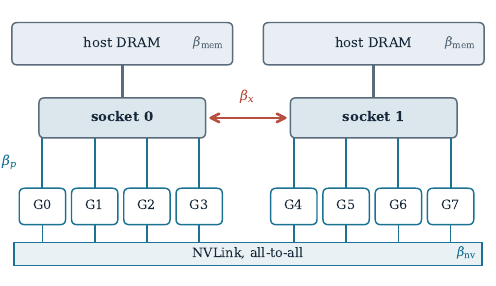}
  \caption{\textbf{Node organization.} Host resources a KV reload traverses. Each GPU has its own PCIe link
  ($\beta_p$) and root port. Each socket serves DRAM at $\beta_{\mathrm{mem}}$, and
  reaching a GPU on the other socket also crosses the fabric ($\beta_x$). NVLink
  joins the GPUs at $\beta_{\mathrm{nv}} \gg \beta_p$, which is what makes a relay
  through a peer cheap. Values in \S\ref{sec:wall:anatomy}.}
  \label{fig:topology}
\end{figure}

A KV reload traverses a chain of host resources, and the narrowest link in that
chain bounds it. The bytes begin in pinned host DRAM. A GPU's copy engine reads
them through the socket's memory controllers, out through a PCIe root port and
switch, and into device memory. Figure~\ref{fig:topology} sketches a high-end
inference node. Two CPU sockets each carry their own DRAM and their own group of
GPUs, an inter-socket fabric joins the sockets, and NVLink connects every GPU to
every other.

Four bandwidths matter. Each GPU reaches its host over one PCIe link of
bandwidth $\beta_p$. Each socket serves DRAM traffic at $\beta_{\mathrm{mem}}$.
A byte bound for a GPU on the other socket must also cross the fabric, whose
achievable bandwidth is $\beta_x$. GPUs exchange data with one another over
NVLink at $\beta_{\mathrm{nv}}$. The first three are host resources, and a
reload consumes them in series. NVLink stands apart. Pinned host memory is
allocated on one socket or the other. Which of these a transfer touches follows
from where its bytes are placed, not from how the copy is issued.

Of the three host resources, the per-GPU link is the narrowest, and it is the
bottleneck of a reload today. Figure~\ref{fig:compute-gap} tracks per-GPU
compute and the host link across four GPU architectures. Compute grew
$18\times$ while the host link has not moved since H100. The B300
negotiates PCIe~Gen6 on the GPU side, but the servers that carry it use host
CPUs with Gen5 root ports, so a deployed node runs the link at Gen5. A Blackwell GPU has
$4.5\times$ more arithmetic per unit of host bandwidth than a V100 did. NVLink
has moved the other way. It now stands at $14\times$ the host link ($900$
against $64$\,GB/s per direction), where on a V100 it stood at $9\times$. That
gap is wide enough to make a relay through a peer GPU worth the extra hop.

The lag has a structural cause: in a PCIe-attached node the CPU and GPU
roadmaps are independent, so a GPU generation can arrive while its host link
waits on a different vendor's root complex.  Vertically integrated parts escape
this by owning both ends, replacing PCIe with a coherent chip-to-chip link, as in
Grace--Blackwell and the announced Vera--Rubin.  We target PCIe-attached nodes and set coherent-attach
machines aside as a different point in the design space
(\S\ref{sec:discussion}).

\section{Characterizing the Host-Memory Wall}
\label{sec:wall}

This section measures what a reload costs, how often the links of other GPUs
sit idle, how far borrowing them scales, and what stops it. All measurements run
on an 8-GPU Blackwell~B300 node. It has two Intel Xeon~6776P
sockets with four GPUs attached to each, all-to-all NVLink between the GPUs,
and a dedicated PCIe switch and root port per GPU, so no two GPUs contend for
an upstream host link.
The serving measurements below use unmodified baselines, and the scaling
measurements use our relay without placement.

Those eight links can carry more than $440$\,GB/s. A reload spread across all
eight reaches $255$\,GB/s, and the last four links contribute only $37$\,GB/s
between them. The interconnect is not the constraint. The host is.

\subsection{Reload Latency on the Critical Path}
\label{sec:wall:ttft}
\begin{figure}
  \centering
  \includegraphics[width=\columnwidth]{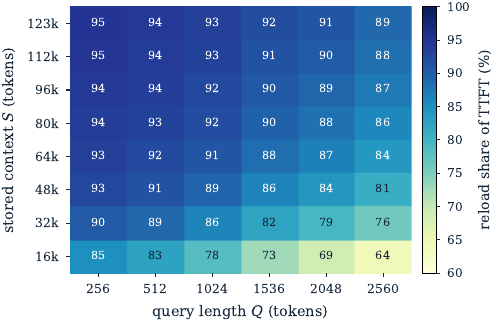}
  \caption{\textbf{Reload share of TTFT.} Share of TTFT spent reloading the cached prefix, over stored context
  $S$ and query length $Q$. The reload dominates whenever the context is long
  relative to the fresh query.}
  \label{fig:loadshare}
\end{figure}

To measure what a reload costs on its own, we serve Gemma-3-27B on one GPU with
direct transfers. Every request reloads its stored context of $S$ tokens from
host memory and then prefills $Q$ new tokens, so TTFT splits into the reload and
the computation that follows it.

Figure~\ref{fig:loadshare} reports the reload's share of TTFT for each pair of
$S$ and $Q$, as the median of 30 trials. It never falls
below $64\%$, and it reaches $95\%$. The share grows with $S$ and shrinks with
$Q$, because the reload moves bytes in proportion to the stored context while
prefill covers only the new tokens. From $80$k tokens on, the reload is at least
$86\%$ of TTFT at every query length we measure. At $123$k tokens with a
$256$-token query it takes $1{,}246$\,ms of a $1{,}314$\,ms TTFT. The same reload
bottleneck extends to mixture-of-experts models. They activate only a few
billion parameters per token, so their prefill is short, but their KV cache is
not: on gpt-oss-120b, Llama-4-Scout and Qwen3-30B-A3B, the reload takes $67$ to
$90\%$ of TTFT at stored contexts of $32$k to $125$k tokens with a $256$-token
query. The reload runs
at $51$\,GB/s in every cell, close to the $55.3$\,GB/s the link carries on its
own, so a faster reload needs more than one link.

\subsection{Idle Links Under Real Serving}
\label{sec:wall:idle}
\begin{figure*}
  \centering
  \includegraphics[width=\textwidth]{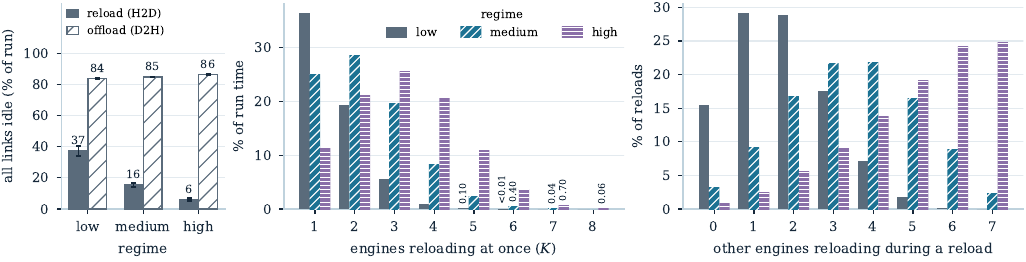}
  \caption{\textbf{Host-link idleness under serving.} Occupancy with eight engines and direct transfers, per
  regime. \textbf{Left:} fraction of the run with \emph{every} link
  idle, by direction. \textbf{Middle:} fraction of run time with $K$ engines
  reloading at once. \textbf{Right:} share of reloads during which $K$ other
  engines reload at some point, not necessarily at once. At least five links are free for $64\%$ of the run even in
  the high regime, and all eight reload together for at most $0.06\%$ of it.
  On average five of the eight links are idle even then. With direct transfers
  a reload still rarely runs alone.}
  \label{fig:idleness}
\end{figure*}

A reload can borrow a peer's link only if that link is free. To measure how
often it is, we run eight engines, one per GPU, under the trace-driven workload
of \S\ref{sec:eval:setup} with direct transfers, so each engine uses only its
own link. We repeat this in three regimes, labeled low, medium and high, in which
$27\%$, $52\%$ and $82\%$ of requests reload from the host tier, with 31 runs
per regime.

The links are idle most of the time. The middle panel of
Figure~\ref{fig:idleness} shows that even in the high regime an average of $2.9$ engines are reloading at
any moment, which leaves five of the eight links free, and all eight reload
together for $0.06\%$ of the run. Offloads occupy the links even less (left panel). No engine
is offloading for $84$ to $86\%$ of the run.

Reloads still overlap under direct transfers, because each one is slow. The
right panel shows that in the high regime only $0.9\%$ of reloads run with no other reload in progress,
and about half overlap reloads from six or seven other engines over their lifetime, although only $2.9$ reload at any moment. The overlap follows from the reload
time and falls once reloads are faster (\S\ref{sec:eval:e2e}).

\subsection{Where Aggregation Stops Scaling}
\label{sec:wall:plateau}

To measure how far aggregation scales, we relay a KV-cache-shaped chunk into one
target GPU and vary the number of participating GPUs. We place the pinned pool
two ways. One puts it entirely on one socket, as a NUMA-oblivious allocator
would. The other splits it across both sockets in proportion to the paths each
drives.

\begin{figure}[t]
  \centering
  \includegraphics{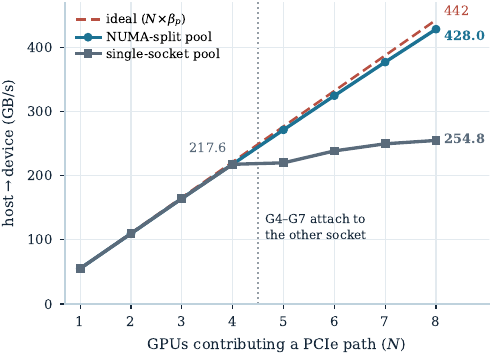}
  \caption{\textbf{Where aggregation stops scaling.} Host-to-device bandwidth versus GPUs contributing a PCIe path.
  Aggregation tracks the ideal $N\!\times\!\beta_p$ line only while every path
  stays on the pool's socket. Past four GPUs, a single-socket pool flattens and
  the last four links add $37$\,GB/s between them. Splitting across both sockets
  restores near-linear scaling to $428$\,GB/s, $97\%$ of ideal.}
  \label{fig:ladder}
\end{figure}

Figure~\ref{fig:ladder} shows the result. The ideal is $N\beta_p$, where
$\beta_p = 55.3$\,GB/s is what one path sustains in the same benchmark.
Aggregation is nearly perfect while
every participating GPU hangs off the socket holding the pool. Four paths reach
$217.6$\,GB/s, $98\%$ of $4\beta_p$. The fifth GPU is the first attached to the
other socket, and from there the curve flattens, ending at $254.8$\,GB/s. The
last four links contribute $37$\,GB/s between them.

Two controls place the cause in the host, not the relay. Splitting the same pool
across both sockets touches no transfer logic at all. It lifts the eight-GPU
figure to $428.0$\,GB/s, $97\%$ of the $442$\,GB/s ideal, and the per-path rate
stays within $3\%$ across the sweep. The plateau also follows the memory and not the
link. Offloads use the faster link, $56.8$ against $55.3$\,GB/s, yet they
plateau lower, at $229.8$\,GB/s, which is the rate at which one socket writes
(\S\ref{sec:wall:anatomy}).

We are not the first to see this. Tang et al.~\cite{tang2025mma} report
multipath transfers plateauing near $245$\,GB/s on an eight-GPU H20 server,
naming inter-socket bandwidth and host DRAM as suspected causes without
isolating either. Yang et al.~\cite{yang2026turbobus} measure a sharper form on
an H800 server. Throughput peaks at $3.6\times$ a single link at four links and
falls to $2.9\times$ at eight, because their allocator splits evenly and the
extra links must cross the interconnect to reach a pool on one node. Their
remedy is to pool only what the host-side path can carry. We instead move the
bytes, so that every link is local to what it carries.

\subsection{Anatomy of the Plateau}
\label{sec:wall:anatomy}

Three host resources can limit an aggregated reload, and on this class of
machine their capacities sit close enough together that the plateau value alone
does not say which one. We measure all three independently of the relay.
Table~\ref{tab:ledger} reports them, writing $\beta_p$ for one PCIe link,
$\beta_{\mathrm{mem}}$ for a socket's DRAM service rate, and $\beta_x$ for the
rate the inter-socket fabric sustains in one direction.

\begin{table}
  \caption{\textbf{Host bandwidth ledger.} Measured for the B300 testbed. The PCIe rows
  use one path of the relay benchmark with $32$\,MiB copies, and the DRAM rows use a CPU-only STREAM kernel bound
  to one socket with 48 threads. The fabric rows route each path to the socket that does not hold its bytes.}
  \label{tab:ledger}
  \centering
  \small
  \begin{tabular}{@{}llr@{}}
    \toprule
    Resource & Configuration & GB/s \\
    \midrule
    \multirow{2}{*}{PCIe link, $\beta_p$}
      & one GPU, host$\to$device        & 55.3 \\
      & one GPU, device$\to$host        & 56.8 \\
    \midrule
    \multirow{3}{*}{Socket DRAM, $\beta_{\mathrm{mem}}$}
      & read only                       & \textbf{255.8} \\
      & write only                      & 231.6 \\
      & mixed $1{:}1$, total            & 227.7 \\
    \midrule
    \multirow{2}{*}{Inter-socket fabric, $\beta_x$}
      & four paths cross, one direction & 183.0 \\
      & eight paths cross, four each way & 160.8 \\
    \bottomrule
  \end{tabular}
\end{table}

A reload spread over $N$ paths, its own link and $N{-}1$ helpers' links, passes
every byte through three of these
resources in series. With the pool placed entirely on socket~$0$, the
configuration measured above, each byte crosses one of the $N$ links, is
served by socket~$0$'s memory controllers, and additionally crosses the fabric if
its path is not attached to that socket. Writing $P_m$ for the set of paths
attached to socket~$m$, the aggregate is capped by the narrowest of the three:
\[
  B \;\le\; \min\big(\underbrace{N\beta_p}_{\text{links}},\;
  \underbrace{\beta_{\mathrm{mem}}}_{\text{one socket's DRAM}},\;
  \underbrace{\textstyle\sum_{p \in P_0}\beta_p + \beta_x}_{\text{egress from socket~}0}\big).
\]

Only the first term grows with $N$, and substituting Table~\ref{tab:ledger}
separates the three cleanly. The eight links offer $8\beta_p = 442$\,GB/s.
Socket~$0$ can egress over its four local paths plus the fabric, $221 + 183 = 404$\,GB/s. Its memory serves a reload, which only reads, at
$255.8$\,GB/s. The DRAM term is the
smallest by a wide margin, and the measured plateau of $254.8$\,GB/s sits within
$0.4\%$ of it. What binds an aggregated reload is the source of the bytes, not
their transport.

Two properties of the memory system make that term the one to read. DDR5
channels are half-duplex, so reads and writes share each channel's bus and a
socket moves about the same total in either direction. It sustains
$228$\,GB/s mixed, against $256$ read-only and $232$ write-only. There is no
separate read budget and write budget to add. That justifies a single
$\beta_{\mathrm{mem}}$ here, and it forces reloads and offloads to share one
budget later (\S\ref{sec:wall:contention}). The ceiling is per socket, not
global. A pool on either socket alone plateaus at $254.8$ or $251.0$\,GB/s, while a
pool split across both reaches $428.0$\,GB/s, where the links bind instead
(\S\ref{sec:eval:bandwidth}).

The third term has slack at the plateau. Crossing sockets is not expensive for
an individual transfer. A single GPU reading a remote pool in a raw copy sustains
$55.7$\,GB/s, the same as locally. Four GPUs reading a pool on the other socket
sustain $183.0$\,GB/s together, all in one direction, and we take that as
$\beta_x$. At the single-socket plateau the four remote paths also read in one
direction. They carry about $127$\,GB/s of the $254.8$, well below it. Loading
the fabric in both directions at once is worse. When we route every path to the
socket that does \emph{not} hold its bytes, four each way, the eight-GPU
aggregate collapses to $160.8$\,GB/s, about $80$\,GB/s per direction. We did
not isolate the cause of that collapse. It does not arise at the plateau, where
the fabric carries traffic one way.

Placement decides which of the two host terms binds. Concentrating the pool on
one socket leaves $\beta_{\mathrm{mem}}$ in the middle term, and every
additional link merely divides that single budget. Splitting the bytes across
both sockets replaces it with $2\beta_{\mathrm{mem}}$, since each socket then
serves only its own share. Splitting does not help by itself. When every path
reads across the fabric, the aggregate falls to $161$\,GB/s, below the
single-socket plateau. With the bytes spread across sockets and each one read
locally, the theoretical aggregate reaches $N\beta_p$. Only the layer that allocates
the pool can arrange that (\S\ref{sec:design:numa}).

\subsection{Reloads and Offloads Share One Budget}
\label{sec:wall:contention}

\begin{figure}
  \centering
  \includegraphics[width=\columnwidth]{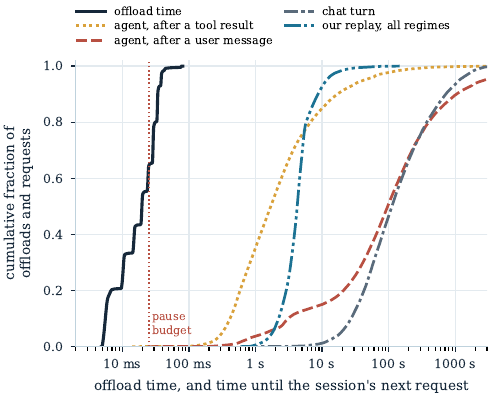}
  \caption{\textbf{Offloads can wait.} Time one offload takes in our runs,
  against the time until the session's next request in two production traces
  and in our replay. The gap makes deferring an offload
  safe.}
  \label{fig:contention}
\end{figure}

Reloads and offloads meet often. With direct transfers, $85$ to $89\%$ of
reloads run while at least one other engine is offloading, and $71$ to $75\%$
while an engine on the same socket is, where the two draw on the same memory
controllers (Table~\ref{tab:ledger}). The meetings are short. An offload moves one
turn's new tokens and takes $20$\,ms at the median, so offloads are in progress
during $11$ to $14\%$ of the time reloads spend transferring.

Only one of the two is urgent. Figure~\ref{fig:contention} compares how long an
offload takes with how long a session waits before its next request, in our
replay and in two production traces with exact session structure, one of agent
sessions~\cite{nixon2026sessions} and one of chat~\cite{wang2025kvcache}. An
offload finishes within $81$\,ms. In the traces, at most $0.03\%$ of next
requests arrive that soon, and fewer than $0.002\%$ within the $25$\,ms pause
budget. Those few requests would not reload either, because a session's cache
is still on the GPU while its offload runs. In our replay, no reload follows
its session's last offload by less than $0.59$\,s. An offload can therefore wait for a reload
without delaying the session's next request, which is what direction-aware
arbitration relies on (\S\ref{sec:design:qos}).

\subsection{Implications for Design}
\label{sec:wall:implications}

A multipath transfer engine is not enough on its own. It can drive eight links,
but it cannot choose where the bytes it reads are placed, and it cannot tell
which of two transfers a user is waiting on. The KV management layer knows both. A
memory-copy interface has no way to say either.

So the two layers have to be built together. The KV management layer apportions its pool so
that every link is local to the bytes it will carry (\S\ref{sec:design:numa}),
and it labels each transfer so the path allocator can hold back the ones nobody
is waiting on (\S\ref{sec:design:qos}).

\section{System Design}
\label{sec:design}

An engine that needs a cached prefix from host memory issues one copy over its
own PCIe link and waits for it. \system{} splits that copy across the links of
GPUs sitting idle, and reads each piece from the socket its GPU is
attached to.

Doing so takes two decisions a copy cannot make for itself. One is where
the bytes are put when the engine stores them (\S\ref{sec:design:numa}). The
other is which transfer wins when a reload and an offload arrive together
(\S\ref{sec:design:qos}). Both act through the relay that borrows the links,
which we describe first (\S\ref{sec:design:relay}).

\subsection{Overview}
\label{sec:design:overview}

Each \emph{relay path} uses a helper GPU twice. The host uploads a slice over
the helper's own PCIe link, and the helper forwards that slice to the target
over NVLink, which is roughly $14\times$ wider than a host link
(\S\ref{sec:background:node}). Every helper a reload recruits adds one more link
to it.

\begin{figure}
  \centering
  \includegraphics[width=\columnwidth]{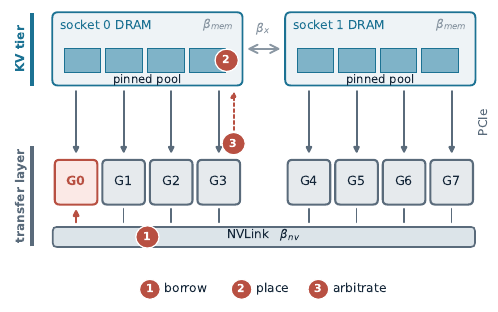}
  \caption{\textbf{\system{} architecture.} Each layer's decisions are marked
  where they take effect. The transfer layer \emph{borrows} the links of idle
  helper GPUs, which forward over NVLink~(1). The KV management layer \emph{places} the pinned
  pool across both sockets, and each part is read through paths of its own
  socket~(2). The transfer layer \emph{arbitrates} directions, pausing an
  in-flight offload for an arriving reload~(3). G0 is the reload target.}
  \label{fig:architecture}
\end{figure}

Turning the idea into a system raises three challenges, which structure this
section and are marked in Figure~\ref{fig:architecture}.

\begin{enumerate}
  \item \textbf{Borrowing links.} Helper GPUs belong to other engines. A
    reload must borrow them without a coordinator, return them as soon as
    their owner needs them, and use only copy engines, so a helper never
    spends compute cycles on another engine's reload (\S\ref{sec:design:relay}).
  \item \textbf{Placing the pool.} All borrowed links read the same pinned
    pool. If it sits on one socket, that socket's DRAM caps the reload
    (\S\ref{sec:wall:anatomy}), so the KV management layer splits the pool across sockets
    (\S\ref{sec:design:numa}).
  \item \textbf{Ordering the directions.} Reloads and offloads share one
    memory budget, but only a reload has a user waiting. The KV management layer serves
    reloads first and makes offloads wait (\S\ref{sec:design:qos}).
\end{enumerate}

Placement acts once, at allocation. Borrowing happens at a reload's first
chunk, and arbitration at every chunk boundary. The engine sees none of it: it issues one
retrieve and gets back full paged blocks.

\subsection{Cooperative Relay Transfer}
\label{sec:design:relay}

Relaying through idle peers is prior work.
DeepPlan~\cite{jeong2023deepplan} forwards model partitions over NVLink,
MMA~\cite{tang2025mma} relays arbitrary host--device traffic through NVLink
peers, and TurboBus~\cite{yang2026turbobus} pools PCIe links across co-located
jobs. We describe our relay because placement and arbitration are built on the
way it borrows helpers. What we claim here is narrower: criticality derived from
transfer direction, and a reload path that writes into the engine's paged KV
blocks with no staging step on the target.

\paragraph{Borrowing helpers.} A GPU can help target $t$ when it is
NVLink-connected to $t$ and is not reloading or already helping another
target. A GPU in the
middle of an offload stays eligible, because the offload yields
(\S\ref{sec:design:qos}). Engines coordinate through a small
shared-memory segment that each maps at startup, with no daemon, MPI, or NCCL
involved. Taking a helper is a single compare-and-swap, so acquisition is
lock-free and two initiators cannot hold the same helper (\S\ref{sec:impl}).

\paragraph{How long a helper is held.} A reload borrows every idle helper at
its first chunk and returns them after its last, so each reload runs over all
the links of the node. A GPU that is offloading counts as idle: the reload
borrows it at once, and the offload checks at its next chunk boundary, finishes
its in-flight chunk and pauses (\S\ref{sec:design:qos}). Under the reload queue
of \S\ref{sec:design:qos}, a helper stays with the reload it serves until that
reload finishes: its owner's own reload waits in the queue and starts once the
helpers are free. The library takes a helper back only for a transfer the queue
does not order, a single-chunk reload or another user of the library such as
model loading. The borrowing reload then returns that GPU at its next chunk
boundary and moves the remaining rounds to its own link, and the owner waits at
most for one in-flight chunk.

\paragraph{Dividing the work.} The unit handed to the relay is one pinned KV
chunk, a tensor $[2, L, T, D]$ holding $K$ and $V$ for $T$ tokens across $L$
layers. The relay splits it \emph{in layer space} into rounds, each moving a contiguous
layer range, a slice, over one path. A reload uses one round per path, and a
slice can be as small as one layer. A chunk too small to amortize relay setup
stays on the direct link.

\paragraph{Pipelined execution.} A reload runs entirely on copy engines. A
round on the direct path is one batched copy from pinned host memory straight
into the engine's paged KV blocks. The batch holds one entry per layer and per
run of consecutive block slots, so the copy itself places the tokens and no
kernel runs on the target. A relay round is two batched copies: host memory to
a staging slot on the helper over the helper's link, then that slot to the
target's paged blocks over NVLink. Each helper has four staging slots and the
two legs run on separate streams, so the host copy of round $i{+}1$ overlaps
the NVLink hop of round $i$. Staging stays on the helper, so paths share no
buffer and do not serialize on one another.

\subsection{NUMA-Aware KV Placement}
\label{sec:design:numa}

Aggregation makes the host memory system, not the links, the bottleneck,
and it can bind in either of two ways: at one socket's DRAM or at the
inter-socket fabric (\S\ref{sec:wall:anatomy}). Placement addresses both. Our
node, like most two-socket GPU servers, attaches half of its GPUs to each
socket, and both sockets have the same memory bandwidth. \system{} therefore
stores every transfer's bytes on the sockets in proportion to the paths each
drives, half on each here, and reads each part only
through the paths of its own socket, so no byte crosses the fabric. The two
halves drain in parallel, and the reload runs at
\[
B_{\text{split}} \;=\; \min\!\big(N\beta_p,\; 2\beta_{\mathrm{mem}}\big),
\]
restoring linear scaling in $N$ up to the node's aggregate memory bandwidth,
the last resource standing and one that placement cannot enlarge.

\system{} realizes this split at allocation time, in layer space. Each cached
chunk is a pinned tensor $[2, L, T, D]$ whose layers are contiguous within the
K and V halves. \system{} gives each socket half of the $L$ layers, binds the
resulting byte ranges with
per-range \texttt{mbind} identically in every chunk slot of the pool, and
registers the \emph{same} part table with the transfer scheduler, which
restricts each part's rounds to paths attached to that part's socket. On a
node with unequal GPU counts per socket, the split follows the number of GPUs
on each. The ladder of Figure~\ref{fig:ladder} exercises unequal splits, $4{:}1$ to
$4{:}3$ at five to seven paths, and each path keeps its rate. Our serving runs
use the even split of the testbed. Binding
and scheduling derive from one table and cannot drift. Placement is fixed at
allocation, for the full set of paths. A transfer that holds paths on only one
socket moves the other socket's part across the fabric, which costs a single
link nothing (\S\ref{sec:wall:anatomy}). A model loader applies
the same rule to weights: it splits each layer's pinned buffer across the
sockets in half (\S\ref{sec:eval:modelload}).

\subsection{Direction-Aware Transfer Arbitration}
\label{sec:design:qos}

Once placement lifts reloads toward the node's aggregate memory bandwidth
$2\beta_{\mathrm{mem}}$, concurrent transfers contend for the same links and the
same DRAM, and the contenders are not equals: a reload sits on
the TTFT critical path, while an offload is background work with a soft
deadline. \system{} classifies every transfer by direction and subordinates
the background class. An offload that observes an active reload anywhere on
the node, tracked in the shared state of \S\ref{sec:design:relay}, stops at
its next chunk boundary. It finishes the one chunk it has committed, leaves the
socket's memory bandwidth to the reload, and resumes once no reload is active.
Offloads never borrow helpers. They run on their own link, which keeps every
idle link free for the next reload. Only
offloads pause, and the pause is bounded: each offload may pause for at most a
budget in total ($25$\,ms in our evaluation), counted from the moment the
engine submits it. On expiry it proceeds on its own direct link regardless, so
offloads are starvation-free and complete even under continuous reload
pressure. The budget trades offload delay against reload bandwidth.

Reloads are also ordered among themselves. \system{} gives each reload the full
relay bandwidth and serves reloads one at a time in arrival order, the
admission rule TurboBus applies to large transfers~\cite{yang2026turbobus}.
Dividing the links among $k$ concurrent reloads of $W$ bytes finishes all of
them together at $kW/B$, where $B$ is the aggregate rate. One at a time, the
$j$-th finishes at $jW/B$, so no reload finishes later and all but the last
finish earlier. The wait is bounded as well. An engine issues one reload at a
time, so at most $N$ reloads are queued, one per GPU. With $B$ close to
$N\beta_p$, the queue drains within about $W_{\max}/\beta_p$, the time
its largest reload would have taken alone on its own link.
Single-chunk reloads bypass the queue. In our serving runs $11$ to $42\%$ of
reloads wait, and $0.8$ to $2.6\%$ finish later than they would have over their own link, small reloads queued behind large ones.

\section{Implementation}
\label{sec:impl}

The transfer engine is a C++/CUDA library with no dependency on MPI, NCCL, or a
privileged daemon. It compiles directly into the KV management layer's native extension, a PyTorch extension
built with pybind11 (our KV management layer is LMCache~\cite{lmcache}), so the engine calls
it from Python with its own tensors. Integrating it there and into the KV management layer's
vLLM~\cite{kwon2023vllm} adapter touched three places: the pinned-pool
allocator (placement, \S\ref{sec:design:numa}), the GPU connector (the relay
entry point), and the adapter's store/load scheduling.

\paragraph{Library interface.}
\system{} exposes a singleton transfer manager: single-tensor copies with
automatic path selection (transfers below a threshold take the direct path,
since relay setup is not amortized at small sizes) and the KV-aware relay
entry of \S\ref{sec:design:relay}.

\paragraph{Helper bookkeeping.} The helper table is a shared-memory segment that
every engine on the host maps at startup. It holds one record per GPU: the
owning process, a three-level activity mark (idle, background transfer, or
critical transfer, the levels \S\ref{sec:design:qos} arbitrates on), and the
target a GPU is currently helping. Taking a helper is one compare-and-swap on
that last field, so it fails closed. Candidates are considered in a fixed order,
the initiator's own GPUs first, then unowned GPUs, then GPUs owned by other
processes. An initiator
acquires its helpers \emph{before} marking its own GPU active. The opposite
order lets two engines each block a GPU the other is waiting to borrow.

\paragraph{Reload queue.} The reload queue of \S\ref{sec:design:qos} is first
come, first served: a ticket lock in a small shared-memory file that every
engine on the node maps. A waiter skips the ticket of an engine whose process
has died.

\paragraph{Round scheduling.} A reload gives each path one round per chunk,
issued as a single batched copy (\texttt{cudaMemcpyBatchAsync}). One call hands
every piece of the round to the copy engines, so the host pays one launch
instead of one per piece. When the
layers do not divide evenly among the paths, the extra layers go to different
paths in successive chunks, so over a whole reload no path carries more than
its share. The slots of a helper are shared by every engine that borrows it; an
engine claims them when it borrows the helper and releases the claim only after its copies
through them complete, so a helper taken back early never lets the next borrower
overwrite a slot still in use.

\paragraph{Batching transfers across a retrieve.}
A reload retrieves many chunks, and treating each as an independent transfer
would borrow the helpers again, re-warm buffers, and drain streams once per chunk. The
connector instead enqueues the chunks of one retrieve as a single batch:
the borrowed helpers, the per-path rotation cursors, and the staging-buffer state
persist from chunk to chunk, and the streams are drained and the helpers
released once, after the last chunk. The check for an owner that wants its GPU back still runs at every
chunk boundary (\S\ref{sec:design:relay}), so batching extends how long a helper is
\emph{used}, not how firmly it is \emph{held}. A chunk's copy plan, its runs of consecutive
block slots, is built on the host from the slot mapping the engine already
holds, so preparing a chunk needs no round trip to the device.

\paragraph{Keeping offloads off the critical path.}
Offloads are issued by a background store worker rather than the engine
thread, so a store that parks under the offload pause
(\S\ref{sec:design:qos}) never stalls an engine step. The engine does not wait
for a store before a load. It keeps a finished request's GPU blocks until that
request's stores have completed, which preserves the KV management layer's read-after-write
correctness. A gate orders the store worker's and the engine thread's relay
calls and gives the engine's own reload priority, so a store hands over at a
chunk boundary and the per-target relay state stays single-threaded.

\paragraph{Placement plumbing.}
The socket split is computed once at pool initialization: the layer split of
\S\ref{sec:design:numa} is applied identically to every chunk slot (one
\texttt{mmap}, per-range \texttt{mbind}, first-touch, then a single
\texttt{cudaHostRegister}), and the same split is registered with the transfer
scheduler, so binding and scheduling cannot drift. Failure is graceful at both levels: if the
geometry or an \texttt{mbind} call does not permit the split, the pool falls
back to the KV management layer's default pinned memory and the relay runs
topology-agnostic.

\paragraph{Use of coding agents.}
We developed \system{} with the assistance of AI coding agents. The agents wrote
and modified code in the transfer library, the integration into the KV management layer and the
experiment harness under our direction. The
characterization of \S\ref{sec:wall}, the placement rule and the arbitration
policy came from the authors, and the agents implemented mechanisms we
specified. We validated the implementation against the unmodified path, and
reloads and model loads are checked to be bit-identical to it.

\section{Evaluation}
\label{sec:evaluation}

We evaluate \system{} from one transfer up to eight engines serving at once. A
single reload runs at $408$\,GB/s, $8\times$ its own link, and the TTFT of a
lone request falls by up to $6.3\times$ (\S\ref{sec:eval:single}). Under
trace-driven serving with eight engines, the median TTFT of reloading requests
falls by $4.3$ to $4.4\times$ over direct transfers (\S\ref{sec:eval:e2e}).
Against NUMA-oblivious multipath the gain grows with load, from $1.48$ to
$1.86\times$ at the median and to $1.99\times$ at the 90th percentile, because
a pool on one socket saturates as demand rises.

\subsection{Experimental Setup}
\label{sec:eval:setup}

We evaluate on the eight-GPU B300 node of \S\ref{sec:wall}, running vLLM built
from source against PyTorch on CUDA~13.0, with \system{} in the LMCache KV management layer
and the transfer library of \S\ref{sec:impl}. Attention runs on FlashInfer,
vLLM's default backend on Blackwell.

Serving experiments replay recorded multi-turn sessions against one engine per
GPU. Each engine serves Gemma-3-27B with FP8 weights and a half-precision KV
cache of $508$\,kB per token, stored in $512$-token chunks and backed by a
$190$\,GiB host tier. Session and turn
sizes are drawn from LongMemEval~\cite{wu2025longmemeval}, and arrival times follow
eight instances of a production serving trace~\cite{nixon2026chutes},
with rates tuned to keep engine utilization high, at about $80\%$. A run lasts 15 minutes and measures $7{,}576$ requests
with a median input of $53$k tokens. Each measured request generates $50$ output tokens, and the rest of the
recorded answer enters the context through prefill. We size the GPU KV pool, and in the
high regime also rotate sessions round-robin, to set how much reuse must
come from the host tier rather than from GPU memory. We report the three regimes of \S\ref{sec:wall:idle}, low, medium and high,
in which $27\%$, $52\%$ and $82\%$ of requests reload from the host tier.

We compare three configurations. \emph{Direct} is
unmodified vLLM and LMCache, where each engine reloads over its own link.
\emph{Multipath} is our stand-in for TurboBus~\cite{yang2026turbobus}: it adds the cooperative relay
with a NUMA-oblivious pinned pool and admits one large transfer at a time, as
TurboBus does for large transfers. TurboBus's own remedy, pooling only
the links local to the pool, would reach $217.6$\,GB/s on this node
(Figure~\ref{fig:ladder} at four paths). We let Multipath use all eight, which
reaches $254.8$\,GB/s. \emph{\system{}} adds
NUMA-split allocation and socket-local path assignment
(\S\ref{sec:design:numa}) and direction-aware arbitration
(\S\ref{sec:design:qos}). The microbenchmarks of \S\ref{sec:eval:bandwidth} isolate placement from the rest.
Under Direct and Multipath each engine's pool lies entirely on the socket of its
own GPU, four pools per socket. Under \system{} each pool is split across both.

Microbenchmark numbers are the median of 30 timed trials after warmup. The
single-request experiments of \S\ref{sec:eval:single} use 30 trials for Direct
and 10 for the other two, and model loading uses 20. For
serving experiments the unit of independence is the run and not the request,
because the eight engines interact: one run yields many requests but only one
realization of the joint schedule. We therefore run each configuration at least
30 times per regime. Each run draws its request sequence from a seed, and all
three configurations replay the same sequence for that seed.

The model-loading experiments of \S\ref{sec:eval:modelload} run outside the
serving engine, in a PyTorch harness that calls the same transfer library. The
weights of Llama-3-8B ($16.1$\,GB) and Llama-2-13B ($26.0$\,GB) sit in pinned
host memory as one buffer per layer. They are loaded when the first request
arrives, and the load is pipelined with the forward
pass~\cite{bai2020pipeswitch}. Direct loads over the target GPU's own link,
Multipath relays with the weights on one socket, and \system{} relays with the
weights split across sockets. There is no admission step, since one model
loads at a time. We report the median of 20 trials, and the output logits are
bit-identical in every configuration.

\subsection{How much of the bandwidth gain comes from placement?}
\label{sec:eval:bandwidth}

Figure~\ref{fig:ladder} gave the aggregate as a function of participating paths.
Here we ask what one reload gains. A raw copy over one path sustains $55.6$ to
$55.7$\,GB/s host to device and $57.3$\,GB/s device to host, uniform to within
$0.2\%$ across the eight GPUs, so no path is privileged in the comparisons below.
The relay benchmark's own path, which Table~\ref{tab:ledger} and
Figure~\ref{fig:ladder} use, sustains $55.3$ and $56.8$\,GB/s, and we take
$55.3$ as $\beta_p$. Inside the engine, LMCache's overhead lowers a direct
reload to $51$\,GB/s.

\begin{table}
  \caption{\textbf{Placement ablation.} Aggregate host-to-device bandwidth at eight paths under four pool
  placements, with the transfer mechanism held fixed. Speedups are against one path.}
  \label{tab:placement}
  \centering
  \small
  \begin{tabular}{@{}lrr@{}}
    \toprule
    Pool placement & GB/s & $\times$ \\
    \midrule
    All on socket 0            & 254.8 & 4.61 \\
    All on socket 1            & 251.0 & 4.54 \\
    Split, socket-local paths & \textbf{428.0} & \textbf{7.74} \\
    Split, every path crossing & 160.8 & 2.91 \\
    \bottomrule
  \end{tabular}
\end{table}

Table~\ref{tab:placement} gives the eight-path aggregate under four pool placements.
With the pinned pool left where a NUMA-oblivious allocator puts it, relaying a
reload across all eight paths raises host-to-device throughput from $55.3$ to
$254.8$\,GB/s, a $4.61\times$ speedup.

Placement supplies the rest of the gain. With the pool split and each part read
through paths attached to the socket holding it, the same eight-path reload
reaches $428.0$\,GB/s, $7.74\times$ a single path and $97\%$ of $8\beta_p$.
Aggregation on its own
therefore delivers about three-fifths of the achievable speedup, and placement
adds a further $68\%$ on top of it.

The gain also depends on transfer size, in a way that matters for KV chunks.
At $2$\,MiB and below all placements coincide, near $195$\,GB/s at $2$\,MiB, because a transfer that
small is bound by per-round setup rather than by bandwidth. The placement
advantage opens at $4$\,MiB, is fully developed by $16$\,MiB, where the split
pool delivers $425.6$\,GB/s against $253.8$\,GB/s for the single-socket pool, and
persists through $128$\,MiB. A $512$-token chunk of Gemma-3-27B is $248$\,MiB. Eight paths carry it as
slices of about $31$\,MiB, half keys and half values, so each copy is about
$16$\,MiB, the size at which the split pool reaches its full advantage.

\begin{figure*}
  \centering
  \includegraphics[width=\textwidth]{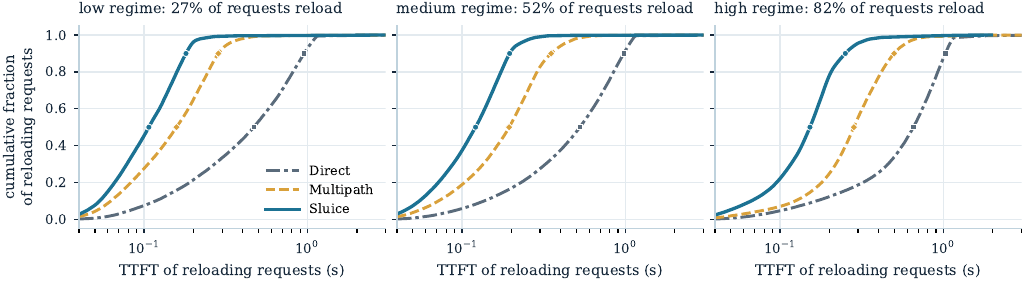}
  \caption{\textbf{End-to-end TTFT of reloading requests.} Trace-driven serving with eight co-resident
  engines, one panel per regime, Direct and Multipath against \system{} on
  identical traces. Medians and p90s are marked. The gain over Multipath grows with the share of
  requests that reload.}
  \label{fig:e2e}
\end{figure*}

\subsection{How much faster is one reload than over its own link, and than under Multipath?}
\label{sec:eval:single}

\begin{table}
  \caption{\textbf{One request on an idle node.} Reload time and TTFT of a request that reloads $S$
  stored tokens and prefills $Q$ new ones, on Gemma-3-27B. The reload time does not depend on $Q$.
  Medians of 30 trials for Direct and of 10 for the other two. The standard deviation is at most
  $3.5$\,ms, and at most $3\%$ of the median. Ratios in the text are computed from unrounded medians.}
  \label{tab:single}
  \centering
  \small
  \begin{tabular}{@{}llrrrr@{}}
    \toprule
    & & \multicolumn{4}{c}{Stored context $S$ (tokens)} \\
    \cmidrule(l){3-6}
    & & $16$k & $32$k & $64$k & $123$k \\
    \midrule
    \multirow{3}{*}{Reload (ms)}
      & Direct    & 162 & 324 & 647 & $1{,}246$ \\
      & Multipath & 34  & 67  & 134 & 258 \\
      & \system{} & \textbf{21} & \textbf{41} & \textbf{82} & \textbf{157} \\
    \midrule
    \multirow{3}{*}{\shortstack[l]{TTFT (ms)\\$Q = 256$}}
      & Direct    & 191 & 358 & 692 & $1{,}314$ \\
      & Multipath & 58  & 95  & 171 & 310 \\
      & \system{} & \textbf{45} & \textbf{68} & \textbf{118} & \textbf{208} \\
    \midrule
    \multirow{3}{*}{\shortstack[l]{TTFT (ms)\\$Q = 1{,}024$}}
      & Direct    & 207 & 375 & 711 & $1{,}334$ \\
      & Multipath & 76  & 114 & 189 & 330 \\
      & \system{} & \textbf{63} & \textbf{87} & \textbf{136} & \textbf{225} \\
    \bottomrule
  \end{tabular}
\end{table}

Table~\ref{tab:single} shows what one reloading request gains when no other
engine competes for the node. We repeat the experiment of
Figure~\ref{fig:loadshare}: one engine serves Gemma-3-27B on one GPU, and every
request reloads a stored context of $S$ tokens and then prefills $Q$ new ones.
The grid covers eight context sizes from $16$k to $123$k tokens and queries of
$256$, $512$ and $1{,}024$ tokens. The table shows four of the context sizes at the
shortest and the longest query.
Under Multipath and \system{} the other seven GPUs are idle and act as helpers.
With nothing to arbitrate, the two differ only in where the pool sits.

The reload runs at $408$\,GB/s under \system{}, against $248$ under Multipath
and $51$ under Direct, at every context size. That is $95\%$ of the
$428$\,GB/s the transfer library reaches outside the engine
(\S\ref{sec:eval:bandwidth}). At $123$k tokens the reload falls from $1{,}246$
to $157$\,ms. The TTFT gain grows with the context and shrinks with the query,
because the reload is a larger part of TTFT when the context is long and the
query short. Over Direct it ranges from more than $3\times$, at $16$k tokens
with a $1{,}024$-token query, to more than $6\times$, at $123$k tokens with a
$256$-token query. Over Multipath it ranges from $1.22\times$ to $1.49\times$
across the same cells, with a median of $1.43\times$, and it comes from
placement alone.

The reload stays the larger part of TTFT for long contexts. Across the grid its share falls from
between $78\%$ and $95\%$ under Direct to between $33\%$ and $75\%$ under
\system{}.

\subsection{Does the gain over Multipath hold under serving load?}
\label{sec:eval:e2e}

Figure~\ref{fig:e2e} shows the TTFT of reloading requests. \system{}'s median is
$107$, $121$ and $152$\,ms in the low, medium and high regimes, $4.3\times$ to $4.4\times$
below Direct in each. Against Multipath the gain grows with load: $1.48\times$,
$1.60\times$ and $1.86\times$ at the median, and $1.58\times$, $1.79\times$ and
$1.99\times$ at the 90th percentile. It holds in every run. Across the seeds,
the ratio of medians stays within $1.44$ to $1.55$, $1.56$ to $1.64$ and $1.83$
to $1.90$.

The gain grows because the workload approaches what one socket can serve. The
low, medium and high regimes ask the node to reload $53$, $111$ and $205$\,GB/s on average.
Both configurations serve reloads one at a time, so they differ in how fast each
one is served. A pool on one socket delivers at most $254.8$\,GB/s
(\S\ref{sec:wall:plateau}), so in the high regime Multipath runs at
four-fifths of its capacity and reloads queue behind one another. \system{}
serves the same demand from $408$\,GB/s inside the engine and stays at half. The rate a reload
obtains, waiting included, shows the difference: under Multipath its median
falls from $231$ to $216$ to $140$\,GB/s as the load rises, while under
\system{} it holds at $375$, $376$ and $364$.

Faster reloads also overlap less. In the high regime, $34\%$ of \system{}'s
reloads run with no other reload in progress, against $12\%$ for Multipath and
$0.9\%$ for Direct. In the low regime the shares are $78\%$, $66\%$ and
$16\%$.

The effect reaches the whole workload. Summed over the eight engines, a run
spends $138$, $313$ and $674$\,s reloading under \system{}, against $246$, $613$
and $1{,}522$\,s under Multipath and $938$, $1{,}970$ and $3{,}662$\,s under
Direct. Over all requests, including those served from GPU memory, mean TTFT
falls from $162$, $301$ and $533$\,ms under Direct to $56$, $82$ and $139$\,ms.

Every engine gains. Across the eight engines the mean TTFT of reloading requests
spans $111$ to $116$\,ms, $125$ to $127$\,ms and $156$ to $164$\,ms under
\system{} in the low, medium and high regimes, and in no run is any engine slower than under
Multipath or Direct.

\subsection{Does placement help a host-to-GPU transfer other than KV reloads?}
\label{sec:eval:modelload}
\begin{figure}[ht]
  \centering
  \includegraphics[width=\columnwidth]{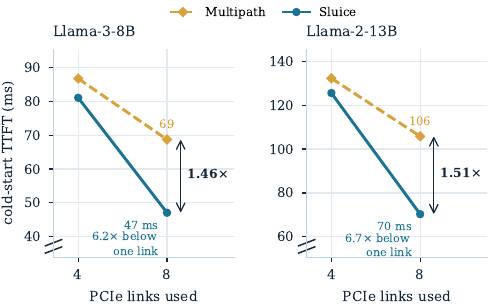}
  \caption{\textbf{Model loading.} Cold-start TTFT of a 19-token prompt with the weights loaded on
  demand, at four and eight PCIe links; the y axis does not start at zero. At eight links the pool
  on one socket holds Multipath back. With one link (Direct) TTFT is $289.6$ and $468.3$\,ms, off the scale.}
  \label{fig:modelload}
\end{figure}

We load Llama-3-8B and Llama-2-13B on demand, as described in
\S\ref{sec:eval:setup}, and vary the number of links from one to eight, adding
them evenly on both sockets. Figure~\ref{fig:modelload} reports the cold-start
TTFT of a 19-token prompt at four and eight links.

Under Direct the load is nearly the whole cost. TTFT is $289.6$ and $468.3$\,ms,
against $18.8$ and $20.7$\,ms with the weights resident, and it equals the time
one link needs to carry the weights: $16.1$\,GB at the $55.7$\,GB/s of a raw copy is $289$\,ms.
More links shorten it in proportion up to four, and the two placements stay
within $7\%$ of each other. At eight links they part. Multipath stops at $68.7$
and $105.8$\,ms, close to the $63$ and $102$\,ms that the single-socket plateau
of $254.8$\,GB/s allows. \system{}, with the weights split across sockets,
reaches $47.1$ and $70.3$\,ms. That is $6.15\times$ and $6.66\times$ below
Direct, and $1.46\times$ and $1.51\times$ below Multipath.

The gain is therefore not specific to KV caches. A workload whose latency is set
by host-to-device copy bandwidth improves in the same way, provided other GPUs'
links are idle while it transfers and its host buffers can be placed across
sockets.

\subsection{How much does pausing offloads protect a reload?}
\label{sec:eval:arbitration}
Multipath and \system{} differ in placement and in arbitration, and the serving
comparison of \S\ref{sec:eval:e2e} does not separate them. Placement sets the rate: a reload that meets no offload runs at
$394$\,GB/s under \system{} and $244$\,GB/s under Multipath, the gap of
\S\ref{sec:eval:single}. To isolate the pause we ran \system{} on one
medium-regime request sequence with the pause off and with a $25$\,ms budget.
A reload with no other reload in flight runs at $398$\,GB/s when no offload
overlaps it. With one, two and three offloads in flight it falls to $368$,
$356$ and $334$\,GB/s without the pause, a loss of $8$, $11$ and $16\%$, and
to $389$, $378$ and $363$\,GB/s with it, a loss of $2$, $5$ and $9\%$.

\subsection{What does lending links cost the other engines?}
\label{sec:eval:overheads}

\paragraph{Buffer memory.} Each engine allocates $192$\,MiB of buffers on its own
GPU and none on the others. $64$\,MiB stage its offloads. The other $128$\,MiB hold
the four $32$\,MiB slots in which a helper stages its share of a reload before
the NVLink hop. A helper serves one reload at a time, so the engines share these
slots: the owner of a GPU allocates them once and exports them, and every engine
that borrows the GPU maps them instead of allocating its own. The cost therefore
does not grow with the number of engines. On an eight-GPU node, the buffers take
$192$\,MiB per GPU, under $0.1\%$ of the $288$\,GB of a B300. They must fit in the memory vLLM leaves unused.

\paragraph{Decode and prefill speed.} Lending links slows the other engines'
decoding slightly. Averaged over a run, an output token under \system{} takes
$1.2$, $2.5$ and $4.5\%$ longer than the $9.4$\,ms it takes under Direct in the
low, medium and high regimes. Under Multipath it takes $2.2$ to $7.8\%$ longer.
Prefill is not affected.

\section{Discussion}
\label{sec:discussion}

\paragraph{Coherent CPU--GPU attach.}
Superchip designs replace the PCIe host link with a coherent chip-to-chip
interconnect, as in Grace--Blackwell and the announced Vera--Rubin generation.
Such a link is far wider than the Gen5 root ports of a conventional server, so
the balance of resources on those machines differs from the one we study here,
and the mechanisms that suit them are not necessarily the ones we describe.
\system{} targets PCIe-attached multi-GPU nodes, which still ship with the
current GPU generation alongside rack-scale superchip systems. Our mechanisms
are software on hardware that already exists. Yang et
al.~\cite{yang2026turbobus} observe that on such machines host memory bandwidth
can fall below what the link carries. Whether host memory remains a
scheduled resource once the link stops being the narrow one is a question for
coherent-attach platforms rather than for this paper.

\paragraph{Models that span several GPUs.} Every engine here uses one GPU.
With tensor parallelism each GPU of a model holds a different part of the KV
cache, and all of them reload at once. Their own links already work in
parallel, so relaying adds bandwidth only through GPUs outside the group. A
two-GPU Llama-3.1-405B engine with six idle peers reloads at $384$\,GB/s under
\system{}, against $250$ under Multipath and $102$ over its own two links.

\section{Related Work}
\label{sec:related}
\paragraph{Multipath host-to-device transfer.}
Sending part of a host transfer through a peer GPU's PCIe link and forwarding
it over the GPU interconnect predates this work.
DeepPlan~\cite{jeong2023deepplan} loads model partitions over several GPUs'
links in parallel, and FaaSTube~\cite{wu2024faastube} routes part of a transfer
through a neighbouring GPU. MMA~\cite{tang2025mma} and
TurboBus~\cite{yang2026turbobus} generalize the idea to arbitrary host--device
traffic. MMA interposes on memory
copies, so it needs no application change. TurboBus pools links across
co-located jobs behind a per-node daemon and admits large transfers one at a
time, a rule we adopt for reloads (\S\ref{sec:design:qos}). All of these systems
and ours move bytes on the GPUs' copy engines.

We differ in what the layer that moves the bytes knows. A transparent copy layer
does not allocate the memory it reads, so it cannot place it, and both MMA and
TurboBus report the resulting ceiling (\S\ref{sec:wall:plateau}). Their remedy
is to use fewer cross-socket links. Ours is to place the pool so that every link
is local. That NUMA placement affects host--GPU transfers has been known since
early multi-GPU systems~\cite{spafford2011numa}. What is new here is that
aggregation makes one socket's memory, not the link, the limit, and that the KV
management layer can place around it. A generic copy also carries no urgency, so TurboBus schedules by size,
while a KV management layer can order transfers by direction. Both systems deliver into a
contiguous tensor, after which a KV management layer still scatters the data into paged
blocks. In \system{} the copies land in the paged blocks directly.

The workloads differ as well. MMA evaluates individual reload and model-switch
events. TurboBus's end-to-end experiments are on-demand model loading and
FlexGen~\cite{sheng2023flexgen}, which keeps most of the KV cache on the host
and reloads it at every decode step, both on a four-GPU node with synthetic
requests. Neither covers prefix reuse, where a whole cached context returns
once per request. We evaluate that case under trace-driven serving with eight
co-resident engines.

SwiftCache~\cite{hu2026swiftcache} overlaps layer-wise KV transfers with
computation and shares KV data between GPUs over NVLink, which hides the reload
where we widen it. Aqua~\cite{kumar2025aqua} offloads to the spare memory of
peer GPUs over the scale-up links and so avoids the host link. It is orthogonal
to our work, which targets data that already sits in host memory.

\paragraph{Model loading and cold start.}
On-demand loading moves a model's weights from host memory when a request
arrives. PipeSwitch~\cite{bai2020pipeswitch} pipelines the load with the forward
pass, layer by layer. ServerlessLLM~\cite{fu2024serverlessllm} shortens the path
from storage to the GPU with a loading-optimized checkpoint format and
locality-aware placement of requests. Both use the target GPU's own link.
DeepPlan~\cite{jeong2023deepplan} adds parallel transmission through other GPUs
and direct host access for layers that need not be copied. \system{} loads
through all idle links and also splits the weights across sockets, so that each
link reads local memory, which is worth $1.46$ to $1.51\times$ at eight links
(\S\ref{sec:eval:modelload}).

\section{Conclusion}
\label{sec:conclusion}

A GPU's host link is narrow, and the idle links of its peers can widen it. We
showed that this stops working at the host memory system: once links are
aggregated, one socket's DRAM sets the rate. \system{} removes that limit by
placing the pinned KV pool across sockets and reading each part over local
links, and it protects reloads from offloads that share the same memory. Under
trace-driven serving on an 8-GPU B300 node, it lowers the median TTFT of
reloading requests by $4.3$--$4.4\times$ over direct transfers and
$1.48$--$1.86\times$ over NUMA-oblivious multipath. A layer that allocates the memory
it reads can schedule it, and a transparent copy layer cannot.

\section*{Acknowledgments}

We thank Amedeo Sapio for helping improve the quality of this work.
For computer time, this research used the resources of the Supercomputing
Laboratory at King Abdullah University of Science and Technology (KAUST) in
Thuwal, Saudi Arabia.

\bibliographystyle{plain}
\bibliography{references}

\begin{thebibliography}{10}

\bibitem{anandtech2024blackwell}
{AnandTech}.
\newblock {NVIDIA Blackwell} architecture and {B200/B100} accelerators
  announced: Going bigger with smaller data.
\newblock \url{https://www.anandtech.com/show/21310}, 2024.

\bibitem{bai2020pipeswitch}
Zhihao Bai, Zhen Zhang, Yibo Zhu, and Xin Jin.
\newblock {PipeSwitch}: Fast pipelined context switching for deep learning
  applications.
\newblock In {\em 14th USENIX Symposium on Operating Systems Design and
  Implementation (OSDI '20)}, pages 499--514, 2020.

\bibitem{fu2024serverlessllm}
Yao Fu, Leyang Xue, Yeqi Huang, Andrei-Octavian Brabete, Dmitrii Ustiugov,
  Yuvraj Patel, and Luo Mai.
\newblock {ServerlessLLM}: Low-latency serverless inference for large language
  models.
\newblock In {\em 18th USENIX Symposium on Operating Systems Design and
  Implementation (OSDI '24)}, pages 135--153, 2024.

\bibitem{gao2024cachedattention}
Bin Gao, Zhuomin He, Puru Sharma, Qingxuan Kang, Djordje Jevdjic, Junbo Deng,
  Xingkun Yang, Zhou Yu, and Pengfei Zuo.
\newblock Cost-efficient large language model serving for multi-turn
  conversations with {CachedAttention}.
\newblock In {\em 2024 USENIX Annual Technical Conference (ATC '24)}, pages
  111--126, 2024.

\bibitem{gim2024promptcache}
In~Gim, Guojun Chen, Seung-seob Lee, Nikhil Sarda, Anurag Khandelwal, and Lin
  Zhong.
\newblock Prompt cache: Modular attention reuse for low-latency inference.
\newblock In {\em Proceedings of Machine Learning and Systems 6 (MLSys '24)},
  2024.

\bibitem{hu2026swiftcache}
Jianmin Hu, Minxian Xu, Sa~Wang, Chong Ma, Min Shen, Kejiang Ye, Lin Qu, and
  Chengzhong Xu.
\newblock {SwiftCache}: Efficient {LLM} serving for multi-turn conversations
  with heterogeneous {KV} cache sharing.
\newblock arXiv:2606.16135, 2026.

\bibitem{jeong2023deepplan}
Jinwoo Jeong, Seungsu Baek, and Jeongseob Ahn.
\newblock Fast and efficient model serving using multi-{GPUs} with
  direct-host-access.
\newblock In {\em Proceedings of the Eighteenth European Conference on Computer
  Systems (EuroSys '23)}, pages 249--265, 2023.

\bibitem{kwon2023vllm}
Woosuk Kwon, Zhuohan Li, Siyuan Zhuang, Ying Sheng, Lianmin Zheng, Cody~Hao Yu,
  Joseph Gonzalez, Hao Zhang, and Ion Stoica.
\newblock Efficient memory management for large language model serving with
  {PagedAttention}.
\newblock In {\em Proceedings of the 29th Symposium on Operating Systems
  Principles (SOSP '23)}, pages 611--626, 2023.

\bibitem{lee2024infinigen}
Wonbeom Lee, Jungi Lee, Junghwan Seo, and Jaewoong Sim.
\newblock {InfiniGen}: Efficient generative inference of large language models
  with dynamic {KV} cache management.
\newblock In {\em 18th USENIX Symposium on Operating Systems Design and
  Implementation (OSDI '24)}, pages 155--172, 2024.

\bibitem{lewis2020rag}
Patrick Lewis, Ethan Perez, Aleksandra Piktus, Fabio Petroni, Vladimir
  Karpukhin, Naman Goyal, Heinrich K{\"u}ttler, Mike Lewis, Wen-tau Yih, Tim
  Rockt{\"a}schel, Sebastian Riedel, and Douwe Kiela.
\newblock Retrieval-augmented generation for knowledge-intensive {NLP} tasks.
\newblock In {\em Advances in Neural Information Processing Systems 33 (NeurIPS
  '20)}, pages 9459--9474, 2020.

\bibitem{lmcache}
Yuhan Liu, Yihua Cheng, Jiayi Yao, et~al.
\newblock {LMCache}: An efficient {KV} cache layer for enterprise-scale {LLM}
  inference.
\newblock arXiv:2510.09665. Code: \url{https://github.com/LMCache/LMCache},
  2025.

\bibitem{liu2024cachegen}
Yuhan Liu, Hanchen Li, Yihua Cheng, Siddhant Ray, Yuyang Huang, Qizheng Zhang,
  Kuntai Du, Jiayi Yao, Shan Lu, Ganesh Ananthanarayanan, Michael Maire, Henry
  Hoffmann, Ari Holtzman, and Junchen Jiang.
\newblock {CacheGen}: {KV} cache compression and streaming for fast large
  language model serving.
\newblock In {\em Proceedings of the ACM SIGCOMM 2024 Conference}, pages
  38--56, 2024.

\bibitem{liu2024kivi}
Zirui Liu, Jiayi Yuan, Hongye Jin, Shaochen Zhong, Zhaozhuo Xu, Vladimir
  Braverman, Beidi Chen, and Xia Hu.
\newblock {KIVI}: A tuning-free asymmetric 2-bit quantization for {KV} cache.
\newblock In {\em Proceedings of the 41st International Conference on Machine
  Learning (ICML '24)}, 2024.

\bibitem{nixon2026chutes}
William Nixon, Jon Durbin, Florian Standhartinger, Haryadi~S. Gunawi, and
  Juncheng Yang.
\newblock A year in {LLM} serving: Workload evolution, caching and
  load-balancing.
\newblock arXiv:2608.13573, 2026.

\bibitem{nixon2026sessions}
William Nixon, Muxin Tian, Yunjia Zheng, Haryadi~S. Gunawi, and Juncheng Yang.
\newblock From requests to sessions: A large-scale characterization of
  human-driven agentic workloads.
\newblock Zenodo, doi:10.5281/zenodo.23903440, 2026.

\bibitem{nvidiaA100}
{NVIDIA Corporation}.
\newblock {NVIDIA A100 Tensor Core GPU}.
\newblock \url{https://www.nvidia.com/en-us/data-center/a100/}.
\newblock Accessed December 2026.

\bibitem{nvidiaH100}
{NVIDIA Corporation}.
\newblock {NVIDIA H100 Tensor Core GPU}.
\newblock \url{https://www.nvidia.com/en-us/data-center/h100/}.
\newblock Accessed December 2026.

\bibitem{nvidiaV100}
{NVIDIA Corporation}.
\newblock {NVIDIA Tesla V100} datasheet.
\newblock
  \url{https://images.nvidia.com/content/technologies/volta/pdf/tesla-volta-v100-datasheet-letter-fnl-web.pdf}.
\newblock Accessed December 2026.

\bibitem{rajbhandari2021zeroinfinity}
Samyam Rajbhandari, Olatunji Ruwase, Jeff Rasley, Shaden Smith, and Yuxiong He.
\newblock {ZeRO-Infinity}: Breaking the {GPU} memory wall for extreme scale
  deep learning.
\newblock In {\em Proceedings of the International Conference for High
  Performance Computing, Networking, Storage and Analysis (SC '21)}, 2021.

\bibitem{sheng2023flexgen}
Ying Sheng, Lianmin Zheng, Binhang Yuan, Zhuohan Li, Max Ryabinin, Beidi Chen,
  Percy Liang, Christopher R{\'e}, Ion Stoica, and Ce~Zhang.
\newblock {FlexGen}: High-throughput generative inference of large language
  models with a single {GPU}.
\newblock In {\em Proceedings of the 40th International Conference on Machine
  Learning (ICML '23)}, pages 31094--31116, 2023.

\bibitem{spafford2011numa}
Kyle Spafford, Jeremy~S. Meredith, and Jeffrey~S. Vetter.
\newblock Quantifying {NUMA} and contention effects in multi-{GPU} systems.
\newblock In {\em Proceedings of the Fourth Workshop on General Purpose
  Processing on Graphics Processing Units (GPGPU-4)}, 2011.
\newblock doi:10.1145/1964179.1964194.

\bibitem{tang2025mma}
Lingfeng Tang, Daoping Zhang, Junjie Chen, Peihao Huang, Feng Jin, Chengguang
  Xu, Yuxin Chen, Feiqiang Sun, and Guo Chen.
\newblock {MultiPath} memory access: Breaking host-{GPU} bandwidth bottlenecks
  in {LLM} services.
\newblock arXiv:2512.16056, 2025.

\bibitem{vaswani2017attention}
Ashish Vaswani, Noam Shazeer, Niki Parmar, Jakob Uszkoreit, Llion Jones,
  Aidan~N. Gomez, {\L}ukasz Kaiser, and Illia Polosukhin.
\newblock Attention is all you need.
\newblock In {\em Advances in Neural Information Processing Systems 30 (NeurIPS
  '17)}, pages 5998--6008, 2017.

\bibitem{kumar2025aqua}
Abhishek Vijaya~Kumar, Gianni Antichi, and Rachee Singh.
\newblock Aqua: Network-accelerated memory offloading for {LLMs} in scale-up
  {GPU} domains.
\newblock In {\em Proceedings of the 30th ACM International Conference on
  Architectural Support for Programming Languages and Operating Systems (ASPLOS
  '25)}, pages 48--62, 2025.

\bibitem{wang2025kvcache}
Jiahao Wang, Jinbo Han, Xingda Wei, Sijie Shen, Dingyan Zhang, Chenguang Fang,
  Rong Chen, Wenyuan Yu, and Haibo Chen.
\newblock {KVCache} cache in the wild: Characterizing and optimizing {KVCache}
  cache at a large cloud provider.
\newblock In {\em 2025 USENIX Annual Technical Conference (USENIX ATC 25)},
  pages 465--482, 2025.

\bibitem{wu2025longmemeval}
Di~Wu, Hongwei Wang, Wenhao Yu, Yuwei Zhang, Kai-Wei Chang, and Dong Yu.
\newblock {LongMemEval}: Benchmarking chat assistants on long-term interactive
  memory.
\newblock In {\em International Conference on Learning Representations (ICLR)},
  2025.

\bibitem{wu2024faastube}
Hao Wu, Junxiao Deng, Minchen Yu, Yue Yu, Yaochen Liu, Hao Fan, Song Wu, and
  Wei Wang.
\newblock {FaaSTube}: Optimizing {GPU}-oriented data transfer for serverless
  computing.
\newblock arXiv:2411.01830, 2024.

\bibitem{xiao2024streamingllm}
Guangxuan Xiao, Yuandong Tian, Beidi Chen, Song Han, and Mike Lewis.
\newblock Efficient streaming language models with attention sinks.
\newblock In {\em 12th International Conference on Learning Representations
  (ICLR '24)}, 2024.

\bibitem{yang2026turbobus}
Xinyu Yang, Kaiqiang Xu, and Kai Chen.
\newblock {TurboBus}: Pooling {PCIe} bandwidth for {LLM} workloads via scale-up
  fabrics.
\newblock In {\em Proceedings of the ACM SIGCOMM 2026 Conference (SIGCOMM
  '26)}, 2026.

\bibitem{yao2025cacheblend}
Jiayi Yao, Hanchen Li, Yuhan Liu, Siddhant Ray, Yihua Cheng, Qizheng Zhang,
  Kuntai Du, Shan Lu, and Junchen Jiang.
\newblock {CacheBlend}: Fast large language model serving for {RAG} with cached
  knowledge fusion.
\newblock In {\em Proceedings of the 20th European Conference on Computer
  Systems (EuroSys '25)}, 2025.

\bibitem{zhang2023h2o}
Zhenyu Zhang, Ying Sheng, Tianyi Zhou, Tianlong Chen, Lianmin Zheng, Ruisi Cai,
  Zhao Song, Yuandong Tian, Christopher R{\'e}, Clark Barrett, Zhangyang Wang,
  and Beidi Chen.
\newblock {H2O}: Heavy-hitter oracle for efficient generative inference of
  large language models.
\newblock In {\em Advances in Neural Information Processing Systems 36 (NeurIPS
  '23)}, 2023.

\bibitem{zheng2024sglang}
Lianmin Zheng, Liangsheng Yin, Zhiqiang Xie, Chuyue Sun, Jeff Huang, Cody~Hao
  Yu, Shiyi Cao, Christos Kozyrakis, Ion Stoica, Joseph~E. Gonzalez, Clark
  Barrett, and Ying Sheng.
\newblock {SGLang}: Efficient execution of structured language model programs.
\newblock In {\em Advances in Neural Information Processing Systems 37 (NeurIPS
  '24)}, 2024.

\end{thebibliography}

\end{document}